\documentclass[traditabstract]{aa}
\usepackage{txfonts}
\usepackage{epsfig}
\usepackage{lscape}
\bibpunct{(}{)}{;}{a}{}{,}    
\usepackage{graphicx,graphics}
\usepackage{color}
\usepackage{ulem}
\usepackage{longtable}
\usepackage{amsmath}
\usepackage{amssymb}
\usepackage{adjustbox}
\usepackage[breaklinks=true, colorlinks=true, urlcolor=blue, citecolor=blue, linkcolor=blue]{hyperref}

\begin{document}

\title{An extremely metal-poor planetary nebula with a high N/O ratio in the isolated dwarf spheroidal galaxy PGC~2801026}

\author{
        I.~A.~Zinchenko\inst{\ref{ARI},\ref{MAO}} \and
        E.~K.~Grebel\inst{\ref{ARI}} \and
        P.~Papaderos\inst{\ref{CAUP}} \and
        J.~M.~V\'{i}lchez\inst{\ref{IAA}} \and
        C.~Kehrig\inst{\ref{IAA}}
}
       
\institute{Astronomisches Rechen-Institut, Zentrum f\"{u}r Astronomie der Universit\"{a}t Heidelberg, M\"{o}nchhofstra{\ss}e 12-14, D-69120 Heidelberg, Germany\label{ARI}
\and
Main Astronomical Observatory, National Academy of Sciences of Ukraine, 
27 Akademika Zabolotnoho St., 03143, Kyiv, Ukraine\label{MAO}
\and
Instituto de Astrofísica e Ciências do Espaço, Universidade do Porto -- CAUP, Rua das Estrelas, PT4150-762, Porto, Portugal \label{CAUP}
\and
Instituto de Astrof\'{i}sica de Andaluc\'{i}a (CSIC), Apartado 3004, 18080 Granada, Spain \label{IAA}
}

\abstract{%
\textbf{Context.} The nitrogen-to-oxygen abundance ratio (N/O) in metal-poor planetary nebulae (PNe) provides a direct probe of the nitrogen production by asymptotic giant branch (AGB) stars in the low-metallicity regime, with implications for the chemical evolution of galaxies and for the interpretation of nitrogen-enhanced systems observed at high redshift. Extremely metal-poor PNe with $12+\log({\rm O/H}) \lesssim 7.5$ are exceptionally rare.\\
\textbf{Aims.} We characterize the physical conditions and chemical abundances of the PN in the isolated dwarf spheroidal galaxy PGC~2801026 (KKr~25) and place it in the context of other metal-poor PNe in nearby dwarf galaxies and of nitrogen-enriched star-forming systems.\\
\textbf{Methods.} We analyzed the optical emission-line spectrum of the PN from the DESI~DR1 value-added catalog and derived the electron temperature, electron density, and ion abundances with the direct ($T_e$) method. Since the optical spectrum does not fully constrain the electron density, we computed the abundance solution at three plausible densities ($n_e = 10^{3}, 10^{4}, and 10^{5}$~cm$^{-3}$) and identified a fiducial high-density value motivated by the non-detection of [\ion{O}{II}]$\lambda$3729 and the high inferred ionization.\\
\textbf{Results.} For the fiducial $n_e = 10^{4}$~cm$^{-3}$, we obtained $T_e([\ion{O}{III}]) \approx 26\,000$~K, $12+\log({\rm O/H}) = 7.20 \pm 0.06$, and $\log({\rm N/O}) = -0.13 \pm 0.20$. The derived abundances place the PN among the most metal-poor PNe that are known to exhibit strong nitrogen enhancement, with N/O substantially higher than in most metal-poor \ion{H}{II} regions and in PNe with a comparable metallicity.\\
\textbf{Conclusions.} The combination of extremely low O/H and high N/O is consistent with theoretical predictions of efficient nitrogen production by low-metallicity AGB stars and supports the role of intermediate-mass stars as efficient nitrogen polluters at very low metallicity. A comparison with the ejecta of AGB models in the N/O--He/H and N/O--N/H diagrams disfavors a massive progenitor and instead sets an upper limit of $\lesssim 2.5$--$3\,M_{\odot}$ on the progenitor mass. Stellar lifetimes and the rapid central-star heating required by the dense highly ionized nebula point to a $1$--$2\,M_{\odot}$ progenitor formed in the intermediate-age star formation episode 1--4~Gyr ago, although a $2$--$3\,M_{\odot}$ progenitor from the weaker recent star formation cannot be excluded.
}


\titlerunning{Extremely metal-poor N-enhanced PN in PGC~2801026}
\authorrunning{Zinchenko et~al.}
\maketitle


\section{Introduction}

The chemical composition of galaxies records the integrated history of stellar nucleosynthesis, gas inflow, outflow, and feedback \citep{Chiappini2003,MaiolinoMannucci2019,PerezDiaz2024}. One of the most informative diagnostics of this history is the nitrogen-to-oxygen abundance ratio (N/O), which traces stellar processing on a wide range of timescales. Nitrogen is produced primarily as a secondary CNO-cycle element at high metallicity, but acquires a primary contribution at low metallicity when newly synthesized carbon is processed into nitrogen during stellar evolution \citep{VincenzoBelfiore2016,MaiolinoMannucci2019}. The interpretation of N/O at low metallicity has been substantially complicated by the recent identification of nitrogen-enhanced star-forming systems at low and high redshift, the origin of which remains debated \citep{Cameron2023,Zinchenko2024,Bhattacharya2025,ArellanoCordova2025,Ji2026}.

Planetary nebulae (PNe) provide one of the few direct empirical constraints on the contribution of asymptotic giant branch (AGB) and super-AGB stars to nitrogen enrichment. Their N/O ratios encode the combined effects of the first, second, and third dredge-up episodes, deep mixing, and, for intermediate-mass progenitors, hot-bottom burning (HBB) at the base of the convective envelope \citep{Marigo2003,Karakas2014}. Modern stellar evolution models predict that AGB stars can efficiently synthesize primary nitrogen, with predicted N/O yields that depend sensitively on initial mass, mass loss, and convective boundary mixing \citep{Doherty2014,Karakas2014,GilPons2018,Ventura2021}. Direct empirical tests of these predictions in the extremely low-metallicity regime are limited, however, because PNe with progenitor metallicities approaching those of the most metal-poor stellar populations are exceptionally rare in the local Universe.

Extremely metal-poor (XMP) PNe with $12+\log({\rm O/H}) \lesssim 7.5$ are known in only a handful of cases. The best-studied example is TS~01 (also designated PN~G\,135.9+55.9 or SBS\,1150+599A), an isolated halo PN with a double-degenerate close-binary core whose oxygen abundance is the lowest measured in any Galactic PN, $\sim 1/70$ of solar \citep{Jacoby2002,Stasinska2010}. Unlike typical PN abundance studies based on direct measurements of optical forbidden lines, the metallicity of TS~01 was primarily constrained through photoionization modeling because its spectrum has a limited number of emission lines. A few PNe in nearby dwarf galaxies approach the XMP regime, including objects in NGC~6822 \citep{GarciaRojas2016}, although most have higher oxygen abundances, typically $12+\log({\rm O/H}) \gtrsim 7.5$. PNe with subsolar metallicities have been identified in several nearby dwarf galaxies, which offer the additional advantage of well-constrained progenitor environments. PNe in the dwarf irregulars NGC~6822, NGC~3109, and Sextans~A/B have $12+\log({\rm O/H}) \approx 7.8$--$8.5$ \citep{Magrini2005,Pena2007,GarciaRojas2016}, while the PNe in the Sagittarius dSph and in the Fornax dSph are also more metal rich than the typical XMP regime \citep{Pequignot2000,Kniazev2007,Kniazev2008}. None of these dSph PNe is known to be XMP, making the identification of new XMP PNe in dwarf hosts particularly valuable for testing AGB enrichment at the lowest metallicities.

Robust abundance determinations in PNe depend critically on a self-consistent treatment of the density and temperature structure of the ionized gas \citep{Kewley2019}. Recent work has shown that when nitrogen and oxygen diagnostics arise from ions with different critical densities, the derived N/O ratio can shift significantly depending on the adopted density and on the assumed temperature relations between zones \citep{ArellanoCordova2026}. In high-excitation nebulae with significant \ion{He}{II} emission, a non-negligible fraction of oxygen is locked in O$^{3+}$, which is not observable in the optical and must be corrected for via an ionization correction factor (ICF) \citep{Izotov2006}. These caveats are particularly relevant for any nebula in which no optical density diagnostics are detected.

We present a new study of the chemical abundances of the PN in PGC~2801026 (also known as KKr~25), a faint, isolated dwarf spheroidal galaxy at a distance of $D = 1.93$~Mpc \citep{Dalcanton2009}. The galaxy has an absolute visual magnitude $M_V = -10.9$ and a mean metallicity of the old stellar population of $\langle[\mathrm{Fe/H}]\rangle \sim -2.1$ \citep{Karachentsev2001}, making it one of the lowest-mass, lowest-luminosity, and most metal-poor isolated dwarf spheroidal galaxy (dSph) known. \citet{Makarov2012} discovered a PN candidate in this galaxy and estimated $12+\log({\rm O/H}) \approx 7.6$ from strong-line spectra with a low signal-to-noise ratio. The new optical spectrum from the Dark Energy Spectroscopic Instrument \citep[DESI;][]{DESIDR1} now allows a much more accurate direct-method determination of the chemical abundances and reveals strong [\ion{O}{III}]$\lambda$4363 and narrow \ion{He}{II}$\lambda$4686 emission, together with prominent [\ion{N}{II}] lines. We used these data to test whether the PN belongs to the rare population of nitrogen-enhanced metal-poor PNe and to assess to which extent the inferred N/O is robust against the recognized systematics of the direct method in dense, highly ionized nebulae.

The paper is organized as follows. In Sect.~\ref{sect:data} we describe the DESI~DR1 spectrum and the emission-line measurements. Section~\ref{sect:abundance} presents the determination of electron temperature, density, and chemical abundances. In Sect.~\ref{section:Discussion} we discuss the results by comparing the PN to other metal-poor PNe, to modern AGB nucleosynthesis predictions, and to nitrogen-enhanced star-forming systems. Section~\ref{section:Summary} summarizes the main conclusions.

\section{Data}
\label{sect:data}

\begin{figure}
\resizebox{0.95\hsize}{!}{\includegraphics[angle=000]{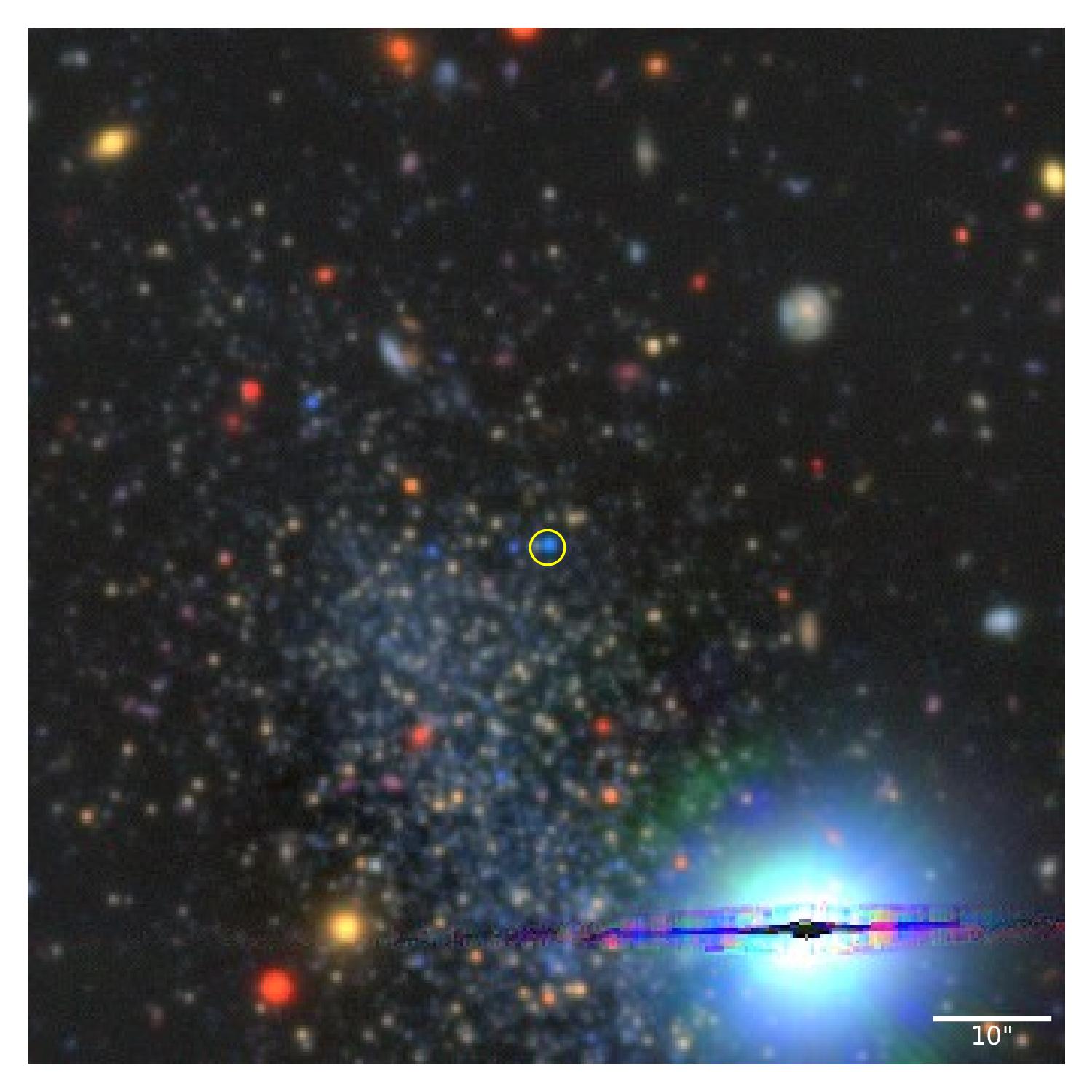}}
\caption{%
Composite optical image of PGC~2801026 in the $g$, $r$, $z$ bands from the Legacy Survey. North is up, and East is to the left. The yellow circle in the center of the image indicates the position of the PN analyzed in this work.
}
\label{figure:image}
\end{figure}

Our analysis is based on the optical spectrum of the PN in PGC~2801026, observed by DESI and released in data release 1 (DR1) with \texttt{TARGETID} 39633315497509118. The position of the PN on the optical image of PGC~2801026 is shown in Fig.~\ref{figure:image}. We adopted emission-line fluxes from the DESI DR1 Stellar Mass and Emission Line Catalog \citep{Zou2024}, which is a value-added catalog (VAC). The DESI catalog reports a heliocentric redshift of $z = -0.000236$, corresponding to a radial velocity of $-70$~km~s$^{-1}$. This is consistent with the value of $-79\pm9$~km~s$^{-1}$ reported by \citet{Makarov2012} for the same object and confirms its association with PGC~2801026. 
The PN velocity also agrees well with the radial velocity of the stellar component of PGC~2801026, $-65 \pm 15$~km~s$^{-1}$ that was measured by \citet{Makarov2012} from long-slit spectroscopy of the galaxy. This further supports the association of the PN with PGC~2801026. We note that the \ion{H}{I} emission detected in the direction of the galaxy at $V_h = -135 \pm 2$~km~s$^{-1}$ \citep{Huchtmeier2000} was attributed to foreground Galactic hydrogen \citep{Karachentsev2001}.

\begin{figure*}[h!]
\resizebox{1.00\hsize}{!}{\includegraphics[angle=000]{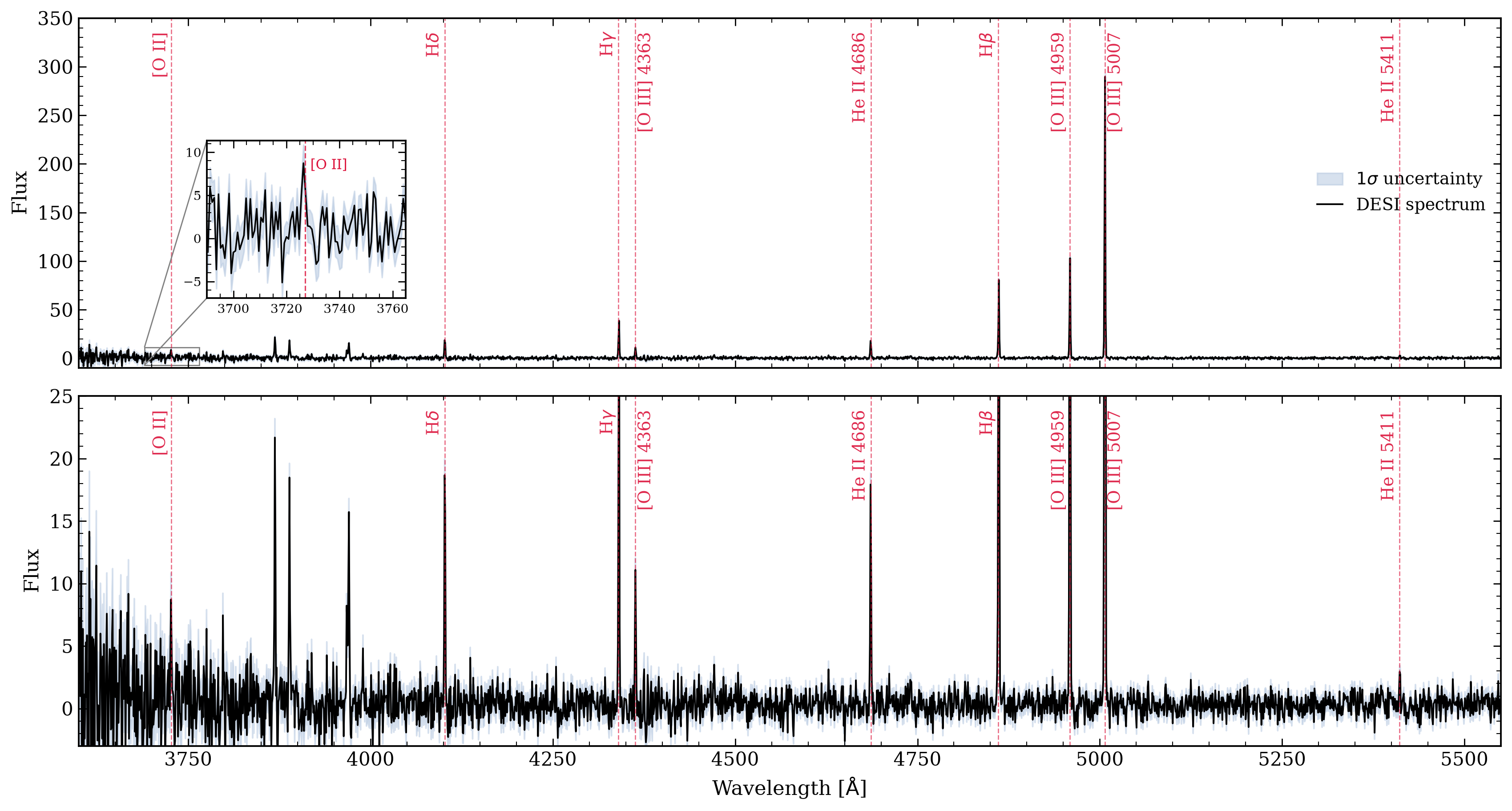}}
\resizebox{1.00\hsize}{!}{\includegraphics[angle=000]{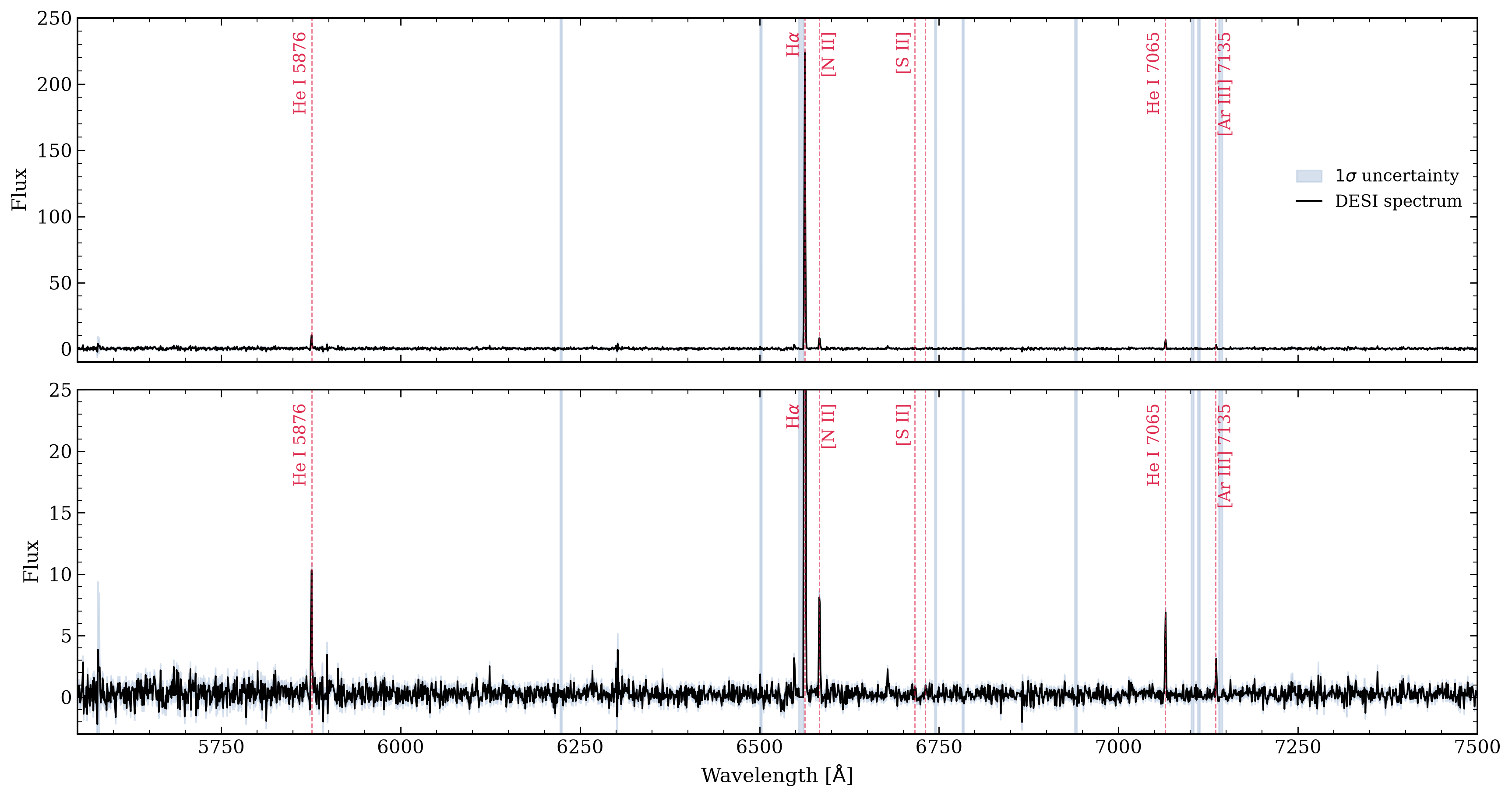}}
\caption{%
DESI spectrum of the PN in PGC~2801026, shown in two segments: 3600--5550~\AA\ (upper two panels) and 5550--7500~\AA\ (lower two panels). In each segment, the upper panel shows the full flux range, and the lower panel shows a stretched ordinate that highlights the weak lines. The light blue shaded region indicates the 1$\sigma$ uncertainty envelope of the spectrum. The dashed vertical red lines mark the expected positions of selected emission lines.
}
\label{figure:spectrum}
\end{figure*}

Compared with the earlier emission-line flux measurements of \citet{Makarov2012}, the DESI spectrum yields detections with a significantly higher quality of [\ion{O}{II}]$\lambda$3727 and of the auroral [\ion{O}{III}]$\lambda$4363 line, enabling a direct $T_e$-based (where $T_e$ stands for the electron temperature) abundance determination for the first time. Table~\ref{table:flux} summarizes the emission-line fluxes, errors, and signal-to-noise ratios (S/Ns) we used in our analysis. We only included fluxes with S/N $> 2$, with the exception of [\ion{O}{II}]$\lambda$3727, for which the catalog uncertainty is not available, but the line is visible in the spectrum (Fig.~\ref{figure:spectrum}). 

The DESI fiber aperture of 1.5\arcsec\ corresponds to a physical scale of $\sim14$ pc at the distance of PGC~2801026. This is much larger than the expected size of a compact PN because typical PN radii are $\lesssim$0.6~pc, while the radii of young and compact PNe are $\lesssim 0.05$~pc \citep[e.g.,][]{FrewParker2010}. High-resolution \textit{HST}/WFPC2 imaging presented by \citet{Makarov2012} showed that the source is unresolved and appears as an isolated blue point source in the stellar color--magnitude diagram, supporting its identification as a PN candidate. Therefore, significant contamination from surrounding diffuse ionized gas appears to be unlikely because the source is unresolved in the HST image, exhibits a high-excitation spectrum with strong He\,II emission, and PGC~2801026 shows no evidence of ongoing star formation or extended H\,II regions.
The optical spectrum exhibits the characteristic high-excitation emission-line properties of planetary nebulae, including strong [\ion{O}{III}]$\lambda\lambda4959,5007$ and prominent He\,{\sc ii}$\lambda4686$ emission, together with the absence of any detectable stellar continuum. Following \citet{Ciardullo2022}, we computed the absolute [\ion{O}{III}]$\lambda5007$ magnitude and obtained $M_{5007}=-3.42$, which places the object near the bright end of the planetary nebula luminosity function for metal-poor systems. For comparison, the empirical bright-end cutoff of the planetary nebula luminosity function is $M^{*}_{5007} \simeq -4.5$ \citep{Ciardullo2022}, so the PN is about $1.1$~mag fainter than the canonical bright-end value. However, the cutoff is not universal. Observations indicate that $M^{*}_{5007}$ fades appreciably in systems with abundances well below that of the LMC \citep{Ciardullo2022}. At the very low metallicity derived here, the PN is therefore expected to lie much closer to the bright end of the local PN luminosity function. Taken together, the unresolved \textit{HST} morphology, the high-excitation spectral features, and the [\ion{O}{III}] luminosity strongly favor a PN interpretation for the source.

\begin{table}
\caption{Emission-line fluxes normalized to H$\beta = 100$ from the DESI~DR1 VAC.}
\label{table:flux}
\centering
\begin{tabular}{l r r r r c c c c c c}  
\hline\hline
Line & Flux & S/N  \\
\hline
{[\ion{O}{II}]$\lambda$3727}   &   12.4 & --- \\ 
{[\ion{O}{II}]$\lambda$3729}   &           --- & --- \\
H$\delta$                      &  31.5$\pm$3.7 & 8.4 \\
H$\gamma$                      &  50.8$\pm$4.3 & 11.9 \\
{[\ion{O}{III}]$\lambda$4363}  &  17.8$\pm$2.6 & 6.8 \\
{\ion{He}{II}$\lambda$4686}    &  27.4$\pm$2.5 & 10.9 \\
{\ion{He}{I} $\lambda$5876}    &  14.3$\pm$2.0 & 7.2  \\
H$\beta$                       &  100.0$\pm$8.2 & 12.2 \\
{[\ion{O}{III}]$\lambda$4959}  &  127.0$\pm$7.6 & 16.7 \\
{[\ion{O}{III}]$\lambda$5007}  &  361.2$\pm$16.0 & 22.6 \\
{\ion{He}{II}$\lambda$5411}    &    4.7$\pm$1.0 & 4.9 \\
{\ion{He}{I} $\lambda$5876}    &  14.3$\pm$2.0 & 7.2 \\
{[\ion{S}{III}]$\lambda$6312}  &  --- & --- \\
{[\ion{N}{II}]$\lambda$6548}   &  4.9$\pm$2.2 & 2.2 \\
H$\alpha$                      &  339.3$\pm$9.7 & 35.0 \\  
{[\ion{N}{II}]$\lambda$6584}   &  15.9$\pm$3.0 & 5.4 \\
{[\ion{S}{II}]$\lambda$6716}   &  --- & --- \\
{[\ion{S}{II}]$\lambda$6731}   &  --- & --- \\
{\ion{He}{I} $\lambda$7065}    & 10.4$\pm$1.2  &  8.6   \\
{[\ion{Ar}{III}]$\lambda$7135} &  4.4$\pm$0.8   &  5.7   \\
{[\ion{O}{II}]$\lambda$7320}   &  --- & --- \\
{[\ion{O}{II}]$\lambda$7330}   &  --- & --- \\
{[\ion{S}{III}]$\lambda$9071}  &  6.0$\pm$1.1 & 5.3 \\
{[\ion{S}{III}]$\lambda$9533}  & 12.3$\pm$1.9 & 6.6 \\
\hline    
\end{tabular}
\tablefoot{Lines listed as with three dashes are not detected at S/N~$>2$ in the DESI spectrum. The flux of [\ion{O}{II}]$\lambda$3727 has no uncertainty reported in the catalog. The \ion{He}{II}$\lambda$5411 flux is measured in this work.}
\end{table}


\section{Determining the chemical abundances}
\label{sect:abundance}

In this section, we describe our method for determining electron densities ($n_e$) and temperatures ($T_e$) along with the chemical abundances. The calculations were performed using the code PyNeb, version 1.1.24~\citep{Luridiana2015}, with the default atomic data dictionary PYNEB\_23\_01.

\subsection{Extinction}

Before we derived the physical properties, the emission-line fluxes were corrected for interstellar extinction by comparing the observed and theoretical Balmer line ratios. Anticipating high electron temperatures typical of metal-poor nebulae, we adopted $T_e = 20\,000$~K and the theoretical ratios $\text{H}\alpha/\text{H}\beta = 2.75$, $\text{H}\beta/\text{H}\gamma = 2.10$, and $\text{H}\gamma/\text{H}\delta = 1.80$. Using the \citet{Fitzpatrick1999} extinction curve, we obtained $c(\text{H}\beta) = 0.264 \pm 0.106$ from $\text{H}\alpha/\text{H}\beta$, but formally negative values from $\text{H}\beta/\text{H}\gamma$ ($c(\text{H}\beta) = -0.21 \pm 0.35$) and $\text{H}\gamma/\text{H}\delta$ ($c(\text{H}\beta) = -0.80 \pm 1.15$). This inconsistency can partly be attributed to the partial masking of the blue wing of H$\alpha$ in the DESI spectrum. The values derived from H$\beta$/H$\gamma$ and H$\gamma$/H$\delta$ are statistically consistent with $c(\text{H}\beta) = 0$ within $1\sigma$, and we therefore adopted $c(\text{H}\beta) = 0$ for the subsequent analysis. Overall, low extinction is typical for metal-poor galaxies~\citep[see, e.g.,][]{Atek2011,Zinchenko2024}.

The absolute flux calibration of the DESI spectra is performed by the spectroscopic pipeline on a per-exposure basis, using standard stars observed on the same tile to calibrate the instrument throughput, and it is accurate to a few percent across the optical range \citep{Guy2023}. A specific concern for the Balmer line ratios in this high-excitation nebula is the contamination of the Balmer lines by the \ion{He}{II} Pickering series, whose members at $\lambda$6560, $\lambda$4859, $\lambda$4339, and $\lambda$4100 are blended with H$\alpha$, H$\beta$, H$\gamma$, and H$\delta$, respectively. Using the \ion{He}{II} emissivities of \citet{StoreyHummer1995} for $T_e = 26\,000$~K and $n_e = 10^{4}$~cm$^{-3}$, scaled to the observed \ion{He}{II}$\lambda$4686 flux, we estimated Pickering contributions of 1.3 -- 1.6\% of the measured H$\alpha$, H$\beta$, H$\gamma$, and H$\delta$ fluxes. Because these contributions are similar in fractional terms, they nearly cancel out in the Balmer line ratios. The strongest unblended Pickering line, \ion{He}{II}$\lambda$5411, is predicted to be $\approx 2\%$ of H$\beta$ for the observed \ion{He}{II}$\lambda$4686 flux. A weak feature is indeed present at this wavelength in the DESI spectrum, with a flux of $4.7 \pm 1.0$\% of H$\beta$ (Table~\ref{table:flux}). The line is thus detected at a significance slightly below $S/N = 5$. Scaling the blended members from this line instead via $\lambda$4686 gives contributions of 2.3 -- 2.9\% to H$\alpha$ to H$\delta$. This is higher by about a factor of two than the $\lambda$4686-based values. Nevertheless, the near-cancellation in the Balmer ratios is unaffected since with either anchor, correcting for the Pickering contribution changes H$\alpha$/H$\beta$ by less than 1\%.

\subsection{Electron density and temperature}

The spectral resolution of DESI ($R = 2000$--$5500$) is sufficient to resolve the [\ion{O}{II}]$\lambda\lambda$3727,3729 and [\ion{S}{II}]$\lambda\lambda$6716,6731 doublets. However, the [\ion{S}{II}] doublet is not detected in our spectrum, and only [\ion{O}{II}]$\lambda$3727 is detected within the [\ion{O}{II}]$\lambda\lambda$3727,3729 doublet. Although a direct measurement of the [\ion{O}{II}]$\lambda$3727/[\ion{O}{II}]$\lambda$3729 ratio is therefore not possible, the non-detection of [\ion{O}{II}]$\lambda$3729 in the spectrum implies a high [\ion{O}{II}]$\lambda$3727/$[\ion{O}{II}]\lambda$3729 ratio, and hence, an electron density in the O$^{+}$ zone exceeding $\sim 10^{4}$~cm$^{-3}$ \citep{Osterbrock2006}. 

Because the optical spectrum does not fully constrain the electron density, we computed the abundance solution at three representative values, $n_e = 10^{3}, 10^{4}, 10^{5}$~cm$^{-3}$, and adopted $n_e = 10^{4}$~cm$^{-3}$ as the fiducial value, consistent with the limit inferred above and with typical densities measured in compact PNe \citep{Kingsburgh1994,DelgadoInglada2020}. The detection of the nebular [\ion{O}{III}]$\lambda\lambda$4959,5007 and auroral [\ion{O}{III}]$\lambda$4363 lines allows a direct determination of the electron temperature in the O$^{++}$ zone. For $n_e \leq 5\times10^{3}$~cm$^{-3}$, where standard \texttt{PyNeb} solutions yield $T_e > 25\,000$~K outside the tabulated range of the atomic tables used by \texttt{getTemDen} method, we applied an analytical approximation calibrated on the \texttt{PyNeb} emissivities,

\begin{equation}
t_3 = \frac{1.44810479}{\log Q_{\rm O3} - 0.8604832 - 0.0357144 \log t_3 - 0.0023127\, t_3},
\end{equation}

where 
\begin{equation}
Q_{\rm O3} = \frac{I(4959) + I(5007)}{I(4363)}
\end{equation}
and $t_3 = T_{\rm e}/10^{4}\,{\rm K}$. This approximation is valid for $4\,000~{\rm K} \le T_{\rm e} \le 35\,000~{\rm K}$ and $n_{\rm e} \lesssim 5\,000~{\rm cm^{-3}}$. The equation was solved iteratively starting from $t_3 = 1$ ($T_e = 10^{4}$~K) until convergence. Uncertainties in $T_e$ were estimated by Monte Carlo sampling.

\begin{figure}
\resizebox{1.00\hsize}{!}{\includegraphics[angle=000]{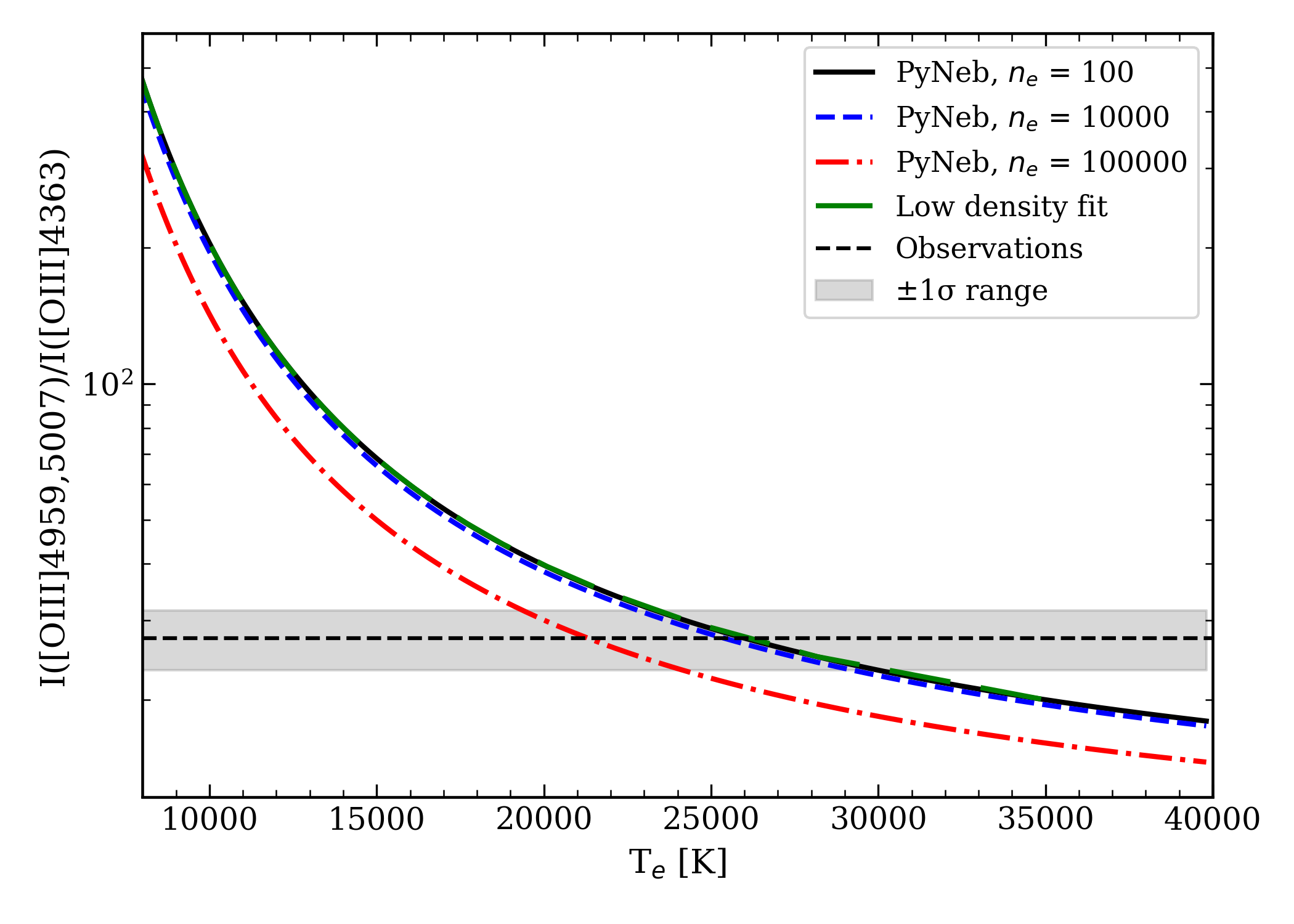}}
\caption{%
[\ion{O}{III}]$\lambda\lambda$4959,5007/[\ion{O}{III}]$\lambda$4363 ratio as a function of electron temperature and density. The black, blue, and red curves represent the \texttt{PyNeb} solutions for $n_e = 10^{2}$, $10^{4}$, and $10^{5}$~cm$^{-3}$, respectively. The green curve shows the low-density approximation and coincides with the solid black line. The dotted gray line and the gray shaded area indicate the observed line ratio and its uncertainty for the PN in PGC~2801026.
}
\label{figure:density-OII}
\end{figure}

Figure~\ref{figure:density-OII} shows that for $n_e \lesssim 10^{4}$~cm$^{-3}$ the computed $T_e$ is essentially density independent, whereas for $n_e \gtrsim 10^{4}$~cm$^{-3}$, the collisional de-excitation of the upper [\ion{O}{III}] levels reduces the inferred temperature. Table~\ref{table:abundance} summarizes the calculated $T_e$([\ion{O}{III}]), with the fiducial value of $T_e$([\ion{O}{III}]) = 26\,000~K for n$_e \sim 10^4$~cm$^{-3}$.

\begin{table*}
\caption{Electron temperatures and ionic abundances for the PN in PGC~2801026 derived assuming three values of $n_e$.}
\label{table:abundance}
\centering
\begin{adjustbox}{width=\linewidth}
\begin{tabular}{l c c c c c c c c c c c}
\hline\hline
$n_e$ & $T_e$([\ion{O}{III}]) & 12+$\log$(O$^{++}$/H) & 12+$\log$(O$^{+}$/H) & 12+$\log$(O$^{3+}$/H) & 12+$\log$(O/H) & 12+$\log$(N$^{+}$/H) & $\log$(N/O) & 12+$\log$(N/H) & He/H \\
(cm$^{-3}$) & (K) & & & & & & \\
\hline
$1\times10^3$ & 26\,000$\pm$2900 & 7.091$\pm$0.073 & 5.675$\pm$0.137 & 6.18 & 7.160$\pm$0.067 & 5.850$\pm$0.095 &  0.174$\pm$0.193 & 7.34$\pm$0.16 & 0.100$\pm$0.015 & \\
$1\times10^4$ & 26\,000$\pm$2900 & 7.093$\pm$0.068 & 6.009$\pm$0.134 & 6.37 & 7.198$\pm$0.063 & 5.882$\pm$0.102 & $-$0.127$\pm$0.195 & 7.08$\pm$0.16 & 0.073$\pm$0.010 \\
$1\times10^5$ & 21\,300$\pm$2400 & 7.296$\pm$0.091 & 6.971$\pm$0.159 & 6.80 & 7.530$\pm$0.099 & 6.264$\pm$0.105 & $-$0.707$\pm$0.226 & 6.82$\pm$0.15 & 0.077$\pm$0.011 \\
\hline
\end{tabular}
\end{adjustbox}
\tablefoot{The fiducial solution corresponds to $n_e = 10^{4}$~cm$^{-3}$.}
\end{table*}

\subsection{Oxygen abundance}

With $T_e$ and $n_e$ in hand, we computed the ionic abundance of O$^{++}$ from the [\ion{O}{III}]$\lambda5007$ flux using the \texttt{PyNeb} \texttt{getIonAbundance} method. For the fiducial $n_e = 10^{4}$~cm$^{-3}$ case, we obtained $12+\log({\rm O^{++}/H}) = 7.117 \pm 0.072$. The O$^{+}$ abundance was derived from [\ion{O}{II}]$\lambda3727$ after estimating $T_e([\ion{O}{II}])$ from $T_e([\ion{O}{III}])$ using the relation of \citet{Garnett1992}. Since the DESI VAC does not provide an uncertainty for the [\ion{O}{II}]$\lambda3727$ flux, we adopted a conservative 30\% uncertainty intended to encompass likely systematic effects. We then obtained $12+\log({\rm O^{+}/H}) = 6.038 \pm 0.165$.

The strong \ion{He}{II}$\lambda4686$ emission, with \ion{He}{II}$\lambda4686$/H$\beta = 0.27$, requires a hard ionizing source and indicates that a non-negligible fraction of oxygen resides in higher-ionization stages. Because optical [\ion{O}{IV}] lines are not available in our data, we estimated the contribution of O$^{3+}$ using two different prescriptions for the ionization correction factor (ICF). First, following the approach commonly adopted for highly ionized \ion{H}{II} regions \citep{Izotov2006}, we used the ratio of He$^{++}$ to He$^{+}$ derived from the \ion{He}{II}$\lambda4686$ and \ion{He}{I}$\lambda5876$ lines. For the fiducial density case, this yielded $12+\log({\rm O^{3+}/H}) \approx 6.37$ and a total oxygen abundance of $12+\log({\rm O/H}) = 7.198 \pm 0.063$, corresponding to $\approx 1/30$ of the solar oxygen abundance ($12+\log({\rm O/H})_{\odot} = 8.69$; \citealt{Asplund2009}). This estimate is considerably lower than the oxygen abundance obtained by \citet{Makarov2012} using the semi-empirical method of \citet{IzotovThuan2007}, which relies on the strong oxygen lines when the auroral [\ion{O}{III}]$\lambda$4363 line is not detected. The metallicity might be higher if $n_e$ is considerably above $10^4$~cm$^{-3}$, reaching 7.53~dex for n$_e = 10^5$~cm$^{-3}$.

We then applied the PN-specific ICF prescriptions of \citet{DelgadoInglada2014} and obtained  $12+\log({\rm O/H}) = 7.268\pm0.104$ for our fiducial case. The correction with the ICF from \citet{DelgadoInglada2014} is therefore slightly larger than in the \citet{Izotov2006} prescription, although the resulting oxygen abundances remain consistent within the uncertainties. The implied O$^{3+}$ abundance in the \citet{DelgadoInglada2014} framework is $12+\log({\rm O^{3+}/H}) \approx 6.64$. 

\subsection{Nitrogen abundance and N/O ratio}

The detection of [\ion{N}{II}]$\lambda$6584 allowed us to estimate the N/O ratio. We first computed $T_e([\ion{N}{II}])$ from $T_e([\ion{O}{III}])$ using the relation of \citet{Garnett1992} and then derived $12+\log({\rm N^{+}/H}) = 5.882 \pm 0.102$ for the fiducial $n_e = 10^{4}$~cm$^{-3}$. Adopting the standard approximation 
\begin{equation}
\frac{N}{O} \approx \frac{N^{+}}{O^{+}},
\end{equation}
we obtained $\log({\rm N/O}) = -0.127 \pm 0.195$. Application of the ionization-dependent PN ICF prescription of \citet{DelgadoInglada2014} yielded $\log({\rm N/O}) = -0.215 \pm0.239$. Thus, the PN-specific ICF modifies the obtained N/O ratio only modestly, and the qualitative conclusion of an elevated N/O relative to metal-poor \ion{H}{II} regions remains unchanged. 
The total nitrogen abundance is $12+\log({\rm N/H}) = 7.08 \pm 0.16$ for the fiducial density, corresponding to $\approx 1/6$ of the solar nitrogen abundance ($12+\log({\rm N/H})_{\odot} = 7.83$; \citealt{Asplund2009}).
The values for the other assumed $n_e$ are listed in Table~\ref{table:abundance}.

\begin{figure*}
\resizebox{1.00\hsize}{!}{\includegraphics[angle=000]{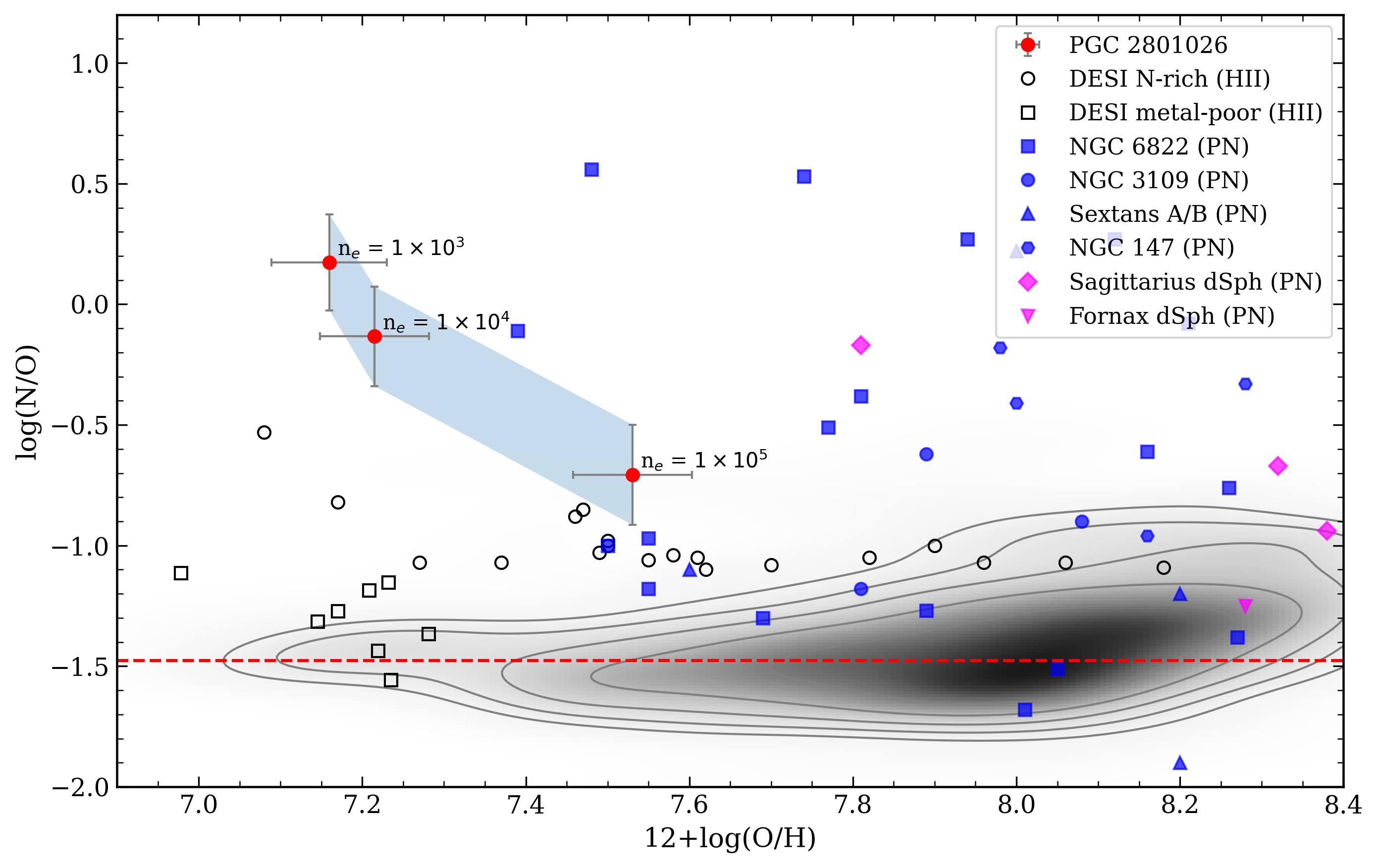}}
\caption{%
N/O vs.\ O/H. The red circles mark the chemical abundance of the PN in PGC~2801026 for the three different assumptions of $n_e$, with the fiducial solution at $n_e = 10^{4}$~cm$^{-3}$. The grayscale map and overplotted contours represent the location of a reference sample of \ion{H}{II} regions and star-forming galaxies with measured oxygen auroral lines compiled in \citet{Zinchenko2024}. The dashed red line shows the median N/O ratio for the low-metallicity end of this sample (below $12+\log({\rm O/H}) = 8.0$). The open black squares represent DESI extremely metal-poor (XMP) galaxies from \citet{Zinchenko2024}, and the open black circles show the extreme N-emitters in star-forming galaxies in DESI DR1 from \citet{Bhattacharya2025}. The filled blue and magenta symbols are individual PNe in nearby dwarf galaxies: NGC~6822 \citep{GarciaRojas2016}, NGC~3109 \citep{Pena2007}, Sextans A/B \citep{Magrini2005}, the Sagittarius dSph \citep{Kniazev2008}, and the Fornax dSph \citep{Kniazev2007}.
}
\label{figure:oh-no}
\end{figure*}

\subsection{Helium abundance}
\label{sect:helium}

We derived the ionic helium abundances from the \ion{He}{I}$\lambda$5876 and \ion{He}{II}$\lambda$4686 lines using the \texttt{PyNeb} recombination emissivities. For the fiducial solution, we obtained ${\rm He^{+}/H^{+}} = 0.048 \pm 0.009$ and ${\rm He^{2+}/H^{+}} = 0.026 \pm 0.003$, giving a total helium abundance ${\rm He/H} = 0.073 \pm 0.010$, or $12+\log({\rm He/H}) = 10.87 \pm 0.06$. The values for the other electron densities are listed in Table~\ref{table:abundance}. Given the high ionization of the nebula, the neutral helium fraction is negligible, and we applied no ICF. The observed \ion{He}{I}$\lambda$7065/$\lambda$5876 ratio of $0.73 \pm 0.13$ significantly exceeds the pure recombination prediction ($\sim 0.35$--$0.41$ for the temperatures and densities considered here). This might indicate an enhancement of \ion{He}{I}$\lambda$7065 by collisional excitation and by radiative transfer effects, as is typical of dense, compact nebulae \citep{MonrealIbero2013}. This fact provides additional qualitative support for a high electron density. We therefore based the He$^{+}$ abundance on \ion{He}{I}$\lambda$5876 alone. Within the systematic spread of the density solutions (${\rm He/H} = 0.073$--$0.100$), the helium abundance is consistent with the solar value (${\rm He/H}_{\odot} \approx 0.085$; \citealt{Asplund2009}) and indicates no strong helium enrichment.

\subsection{Uncertainties of the abundance determination}
\label{sect:uncertainties}

All uncertainties quoted in Table~\ref{table:abundance} are $1\sigma$ values derived from a Monte Carlo simulation in which the measured line fluxes were perturbed simultaneously, so that the correlations between $T_e$, the ionic abundances, and the He-based ionization correction for O$^{3+}$ were propagated consistently into the total abundances and abundance ratios. It is interesting to note that the logarithmic uncertainty of the total oxygen abundance is smaller than that of some individual ionic abundances. The total O/H is a sum dominated by O$^{++}$, so its absolute uncertainty is close to that of O$^{++}$, while its relative (logarithmic) uncertainty is diluted by the larger total.

The chemical abundances derived above are subject to a non-trivial systematic uncertainty due to the limited density and ionization diagnostics available from the optical spectrum alone. As Table~\ref{table:abundance} shows, the inferred $\log({\rm N/O})$ varies from $+0.18$ at $n_e = 10^{3}$~cm$^{-3}$ to $-0.71$ at $n_e = 10^{5}$~cm$^{-3}$. \citet{ArellanoCordova2026} have recently shown that when UV and optical diagnostics from different ionization zones are combined without a fully self-consistent density and temperature treatment, the resulting N/O ratio in compact, highly ionized nebulae can be biased.

For the PN in PGC~2801026, the non-detection of the [\ion{S}{II}] and of [\ion{O}{II}]$\lambda$3729 suggests $n_e \gtrsim 10^{4}$~cm$^{-3}$, although no direct density diagnostic is available. The strong \ion{He}{II}$\lambda$4686 emission requires a hard ionizing source and a non-negligible O$^{3+}$ fraction. The latter contribution is captured by the \citet{Izotov2006} and \citet{DelgadoInglada2014} ICFs and shifts the total O/H upward by $\sim 0.1$~dex relative to a calculation that only uses O$^{+}+$O$^{++}$. Even after this correction, however, several systematics remain. First, the use of the \citet{Garnett1992} $T_e$([\ion{O}{II}])--$T_e$([\ion{O}{III}]) relation is not necessarily valid at the very high temperatures derived here. Second, the assumption that the N$^{+}$/O$^{+}$ ratio traces the total N/O ratio can be inaccurate in highly ionized regions where the bulk of the nitrogen and oxygen budget is stored in N$^{++}$, O$^{3+}$, and at higher ionization stages.

\begin{figure*}
\resizebox{1.00\hsize}{!}{\includegraphics[angle=000]{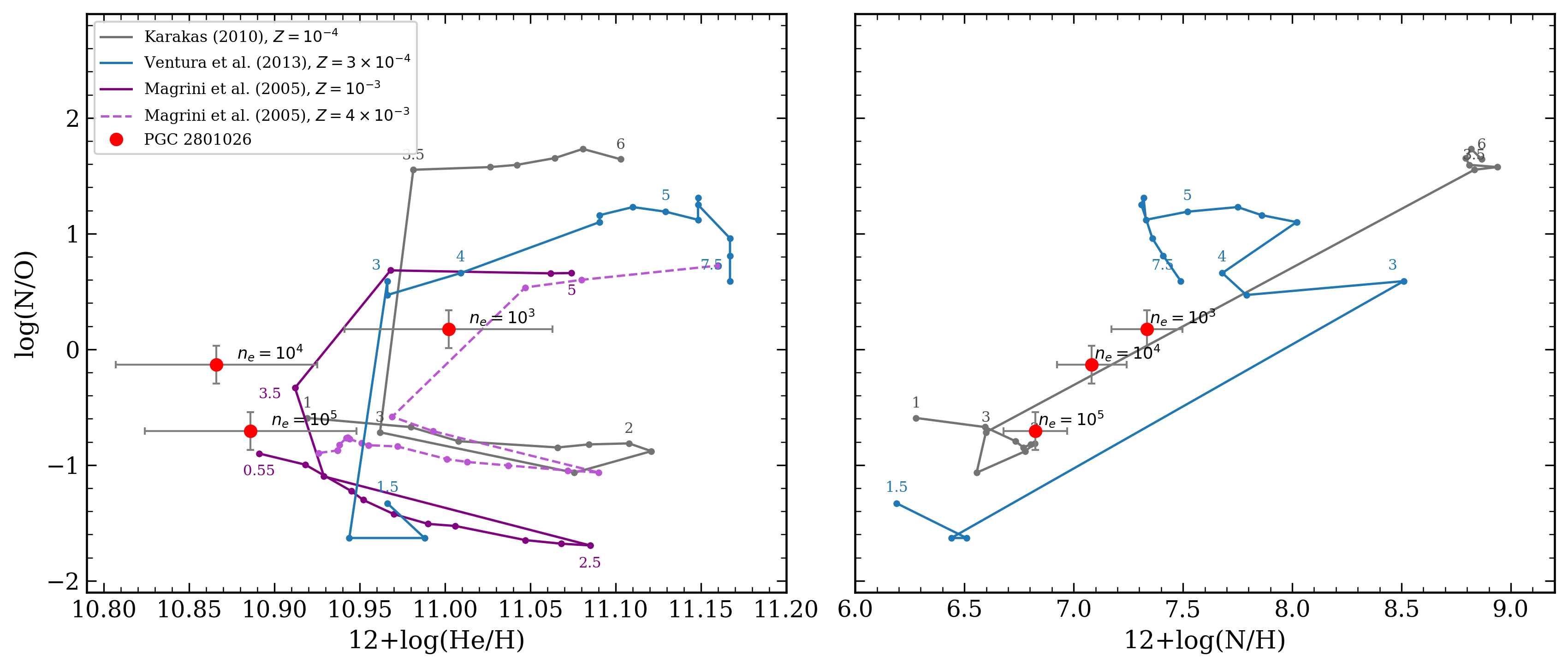}}
\caption{$\log({\rm N/O})$ as a function of $12+\log({\rm He/H})$ (left) and $12+\log({\rm N/H})$ (right) for the PN in PGC~2801026. The filled red circles show the three abundance solutions listed in Table~\ref{table:abundance}. The solid gray line shows the mass-weighted average ejecta composition of the $Z=10^{-4}$ AGB models of \citet{Karakas2010}, with labels indicating the initial stellar mass in $M_{\odot}$. The blue curve shows yields from \citet{Ventura2013}. The purple curves show the synthetic TP-AGB tracks of \citet[][their Fig.~9]{Magrini2005} for $Z=10^{-3}$ (solid) and $Z=4\times10^{-3}$ (dashed), illustrating the effect of metallicity on the predicted abundance sequence. These tracks are only available in the N/O--He/H plane and therefore only appear in the left panel. }
\label{figure:no-heh-nh}
\end{figure*}

\section{Discussion}
\label{section:Discussion}

The PN in PGC~2801026 occupies an unusual position in the ${\rm N/O}$--${\rm O/H}$ plane (Fig.~\ref{figure:oh-no}). Its oxygen abundance is one of the lowest measured in any PN in the Milky Way and nearby galaxies, while its N/O ratio is substantially elevated compared to metal-poor \ion{H}{II} regions. In the following subsections, we examine the implications of this finding for AGB nucleosynthesis at very low metallicity.

\subsection{Nitrogen enrichment by low-metallicity AGB stars}
 
Modern stellar evolution calculations predict that intermediate-mass AGB and super-AGB stars are efficient producers of primary nitrogen at low metallicity. The relevant physical processes are well established: (i) the third dredge-up, which mixes freshly synthesized $^{12}$C into the convective envelope, providing the seed nuclei for subsequent CNO processing; and (ii) HBB at the base of the convective envelope of intermediate-mass AGB stars ($M \gtrsim 4$--$5\,M_{\odot}$), which converts $^{12}$C and $^{16}$O into $^{14}$N \citep{Marigo2003,Karakas2010,Karakas2014,Ventura2013}. In the low-metallicity regime, the scarcity of preexisting CNO catalysts means that primary nitrogen production becomes dominant, and the resulting N/O yields scale almost independently of initial metallicity \citep{Doherty2014,KarakasLugaro2016,Ventura2021}. Although the predicted yields depend on the adopted prescriptions for convective boundary mixing, mass loss, and the second dredge-up and are therefore uncertain by a factor of a few \citep{GilPons2018}, the qualitative prediction is robust: intermediate-mass AGB stars at very low metallicity can release N/O ratios well in excess of the $\log({\rm N/O}) \sim -1.5$ that characterizes \ion{H}{II} regions at similar O/H \citep{Zinchenko2024,Zinchenko2026}.

Fig.~\ref{figure:no-heh-nh} compares the measured abundances of the PN with published low-metallicity AGB yield grids in the $\log({\rm N/O})$ versus $12+\log({\rm He/H})$ and versus $12+\log({\rm N/H})$ diagrams. Together, these separate the production of new nitrogen from the destruction of oxygen, which both raise N/O, and helium in addition traces the integrated processing of the envelope. We used the mass-weighted ejecta of \citet{Karakas2010} at $Z=10^{-4}$ and of \citet{Ventura2013} at $Z=3\times10^{-4}$, which is the metallicity that is closest to that of the PN itself ($Z \approx 5\times10^{-4}$), together with the synthetic TP-AGB tracks of \citet{Magrini2005} at $Z=10^{-3}$ and $4\times10^{-3}$.

The substantial mismatch between the different model grids and between the models and our inferred abundances might arise from several systematic effects. The stellar yields themselves remain uncertain, and the mass at which HBB begins differs by about $1\,M_{\odot}$ among published models. Consequently, the progenitor mass cannot be constrained more precisely than to the vicinity of the HBB threshold \citep{GilPons2018}. Differences in metallicity alone are unlikely to account for the discrepancy. The two tracks of \citet{Magrini2005} show that increasing $Z$ raises the N/O ratio of the low-mass models, but also shifts the beginning of the N/O increase to higher helium abundances.

The elevated N/O ratio is also qualitatively reminiscent of the so-called type~I planetary nebulae, traditionally interpreted as descendants of relatively massive AGB progenitors that experienced HBB \citep{Peimbert1978,KingsburghBarlow1994}. We caution, however, that the classical type~I criterion ($\log({\rm N/O}) > -0.1$ in the Galactic context) was calibrated for Galactic disk PNe at near-solar metallicity, and its applicability at the extremely low metallicity of PGC~2801026 is uncertain. Moreover, the object does not satisfy the helium criterion of the original type~I definition, ${\rm He/H} \gtrsim 0.125$ \citep{PeimbertTorresPeimbert1983} as we derived ${\rm He/H}=0.073\pm0.010$ for the fiducial solution and ${\rm He/H}\leq0.100$ for all three density solutions (Table~\ref{table:abundance}). The PN is therefore not a classical type~I object despite its enhanced N/O ratio.

Taken together, the relations between the abundances of N, O, and He place additional constraints on the PN progenitor. Strong HBB is excluded, and the data favor a progenitor of $\lesssim 2.5$--$3\,M_{\odot}$, at or just below the HBB threshold, at which the nitrogen enhancement was produced by CNO processing of dredged-up carbon without a substantial enrichment of the envelope in helium. This is an upper limit. The N/O--He/H and N/O--N/H diagrams exclude a progenitor massive enough to have experienced strong HBB, but the models do not require the progenitor to have been as massive as $2.5$--$3\,M_{\odot}$ because the low-mass models of \citet{Karakas2010} reach $\log({\rm N/O}) \approx -0.6$ without HBB. A low-mass progenitor is also expected from the stellar populations of the host galaxy. \citet{Makarov2012} dated the main star-forming event in PGC~2801026 to $12.6$--$13.7$~Gyr ago and reported that about 60\% of the total stellar mass formed during this event, with $[\mathrm{Fe/H}] = -1.6$ to $-1$. They also reported indications of intermediate-age star formation between 1 and 4~Gyr, with no significant signs of metal enrichment for these stars. Fits to their integrated spectrum attribute 70--100\% of the light to stars 2--14~Gyr old, with a possible younger component. Although the bright absolute magnitude of $M_{5007}=-3.42$ and the strong \ion{He}{II}$\lambda4686$ emission require a hot and relatively luminous central star, they do not necessarily imply a massive progenitor. Modern post-AGB evolutionary models predict substantially faster evolution and luminosities higher by $\sim$0.1--0.3 dex than older calculations for a given remnant mass over a wide range of metallicities, reducing the core mass required to produce a bright, highly ionized planetary nebula \citep{MillerBertolami2016}.

\begin{figure}
\resizebox{1.00\hsize}{!}{\includegraphics[angle=000]{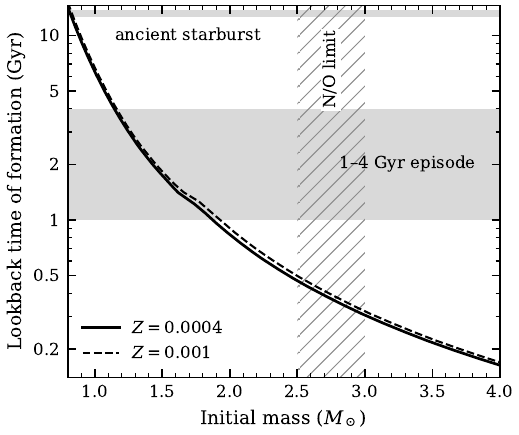}}
\caption{%
Formation lookback time of stars leaving the AGB today as a function of initial mass, taken from the Padova2000 isochrones of \citet{Girardi2000} for $Z = 4\times10^{-4}$ (solid) and $10^{-3}$ (dashed). The gray bands show star formation episodes of \citet{Makarov2012}, and the hatched band shows the upper limit on the progenitor mass from Fig.~\ref{figure:no-heh-nh}.
}
\label{figure:sfh-prog}
\end{figure}

Because stellar lifetimes fall steeply with initial mass, a PN observed today dates the birth of its progenitor. We evaluate this mapping with the Padova2000 isochrones of \citet{Girardi2000}, which \citet{Makarov2012} also used to derive the star formation history. The initial masses of stars that leave the AGB now were $\approx 0.8\,M_{\odot}$ if the stars formed in the ancient star-forming event and $1.1$--$1.9\,M_{\odot}$ if they formed 1--4~Gyr ago (Fig.~\ref{figure:sfh-prog}). A $2.5$--$3\,M_{\odot}$ progenitor would have formed only $0.3$--$0.5$~Gyr ago, when the star formation rate was much lower than during the 1--4~Gyr episode \citep[$0.7 \pm 0.3 \times 10^{-4}\,M_{\odot}$~yr$^{-1}$ over the last 1~Gyr;][]{Makarov2012}. The properties of the nebula favor the younger population. The strong \ion{He}{II}$\lambda$4686 emission requires $T_{\rm eff} \gtrsim 10^{5}$~K. In the models of \citet{MillerBertolami2016}, the $\approx 0.53\,M_{\odot}$ remnant of an ancient-starburst progenitor needs 20--60~kyr to reach this temperature. By then, a nebula expanding at 20--30~km~s$^{-1}$ has grown to $\sim$1~pc. The remnant of a $1$--$2\,M_{\odot}$ progenitor reaches it within a few thousand years, when the nebula is much smaller and denser, consistent with the high density indicated by the non-detection of [\ion{O}{II}]$\lambda$3729 and the enhanced \ion{He}{I}$\lambda$7065 line (Sect.~\ref{sect:helium}). Being three to five times more luminous, this remnant also accounts more easily for the bright [\ion{O}{III}]$\lambda$5007 emission. The PN is therefore most plausibly the descendant of a $1$--$2\,M_{\odot}$ star of the intermediate-age population. A $2$--$3\,M_{\odot}$ progenitor formed during the weaker star formation of the last 1~Gyr cannot be excluded, but is less likely.

\subsection{Comparison with other metal-poor planetary nebulae}
 
Among the existing sample of PNe with direct abundance measurements, TS~01 (PN~G\,135.9+55.9; SBS\,1150+599A) remains the best-established example of a PN with substantially lower oxygen abundance than the PN in PGC~2801026. \citet{Stasinska2010} derived nebular C, N, O, and Ne abundances of $1/3.5$, $1/4.2$, $1/70$, and $1/11$ relative to solar abundances, respectively, from a detailed photoionization model that took all observational constraints into account. Unlike the present work, the TS~01 abundances were constrained using photoionization modeling that incorporated UV spectroscopy from \textit{FUSE} and \textit{HST} because emission lines of heavy elements were mostly absent in the optical spectra. The resulting N/O ratio of TS~01 is $\log({\rm N/O}) \approx 0.1$ to $0.5$, depending on the modeling assumptions. The PN in PGC~2801026 appears to have a comparably elevated or higher N/O ratio than TS~01 when the systematic uncertainties of the two objects are taken into account, although the comparison is complicated by the very different ionization conditions and stellar properties. TS~01 is powered by a close double-degenerate binary nucleus, whereas the central source of the PN in PGC~2801026 has not yet been characterized.
 
The PNe in the dwarf irregulars NGC~6822, NGC~3109, and Sextans~A/B roughly span $12+\log({\rm O/H}) \approx 7.5$--$8.3$ and $\log({\rm N/O}) \approx -1.9$ to $+0.2$ \citep{Magrini2005,Pena2007,GarciaRojas2016,RicherMcCall2007}. The PNe in the Sagittarius dSph \citep{Pequignot2000,Kniazev2008} and the single PN in the Fornax dSph \citep{Kniazev2007} are also confined to this range. None of these PNe clearly reaches the low oxygen abundance inferred for the PN in PGC~2801026. The PN in PGC~2801026 therefore represents a valuable extension of the dwarf galaxy PN sample toward lower metallicity, providing an important benchmark for PN abundance studies at $12+\log({\rm O/H}) \lesssim 7.5$.
 
It is worth emphasizing that PGC~2801026 is also one of the lowest-luminosity, lowest-mass, and most isolated metal-poor (with a stellar metallicity of $[\mathrm{Fe/H}] \sim -2.1$) dSphs in which a PN has been identified. Only two other dSphs (Fornax and Sagittarius) host known PNe, and in both cases, the PN samples reflect higher-metallicity progenitor populations. The detection of a low-metallicity nitrogen-enhanced PN in such an extreme dwarf environment is therefore rare among the local PNe sample and provides empirical support for the role of AGB stars in driving substantial nitrogen enrichment of the local interstellar medium at metallicities approaching those of the most metal-poor stellar populations in the local Universe \citep[see also][]{RicherMcCall2007,Kirby2008,Kirby2013,Simon2019}.

The elevated N/O ratio in the PN of PGC~2801026 is qualitatively similar to the nitrogen enhancement recently reported in several compact high-redshift galaxies discovered with the James Webb Space Telescope (JWST)
\citep[e.g.,][]{Cameron2023,Isobe2023,MarquesChaves2024,Senchyna2024,Curti2025,ArellanoCordova2025}. While the physical origin of the nitrogen enhancement is likely different in PNe and high-redshift galaxies, the similarity of their abundance patterns highlights the possibility of efficient nitrogen enrichment by different feedback processes.
 
\subsection{Robustness of the nitrogen enhancement}

Despite the density- and ICF-related caveats discussed in Sect.~\ref{sect:uncertainties}, our main qualitative result is robust. Across the full range of plausible $n_e$ explored in Table~\ref{table:abundance}, the PN in PGC~2801026 remains well above the median $\log({\rm N/O}) \approx -1.5$ characteristic of metal-poor \ion{H}{II} regions \citep{Zinchenko2024}, and it remains in the rare class of PNe with $12+\log({\rm O/H}) \lesssim 7.6$. The absence of UV semi-forbidden lines (e.g., \ion{N}{III}]$\lambda$1750, \ion{N}{IV}]$\lambda$1486, \ion{C}{III}]$\lambda$1909, and \ion{O}{III}]$\lambda$1666) in our dataset prevents a fully self-consistent determination of the ionization structure and density stratification. Refining the absolute level of the N/O enhancement and disentangling intrinsic chemical enrichment from any residual systematic bias will require UV spectroscopy of the density- and temperature-sensitive C, N and O lines, as previously emphasized by \citet{ArellanoCordova2026}.

\section{Conclusions}
\label{section:Summary}

We have presented a new study of the chemical abundances of the planetary nebula in the isolated dwarf spheroidal galaxy PGC~2801026, based on the new optical spectrum from DESI~DR1. Our main findings are summarized as follows.

\begin{itemize}
\item The DESI spectrum reveals strong auroral [\ion{O}{III}]$\lambda$4363 emission, prominent [\ion{N}{II}] lines, and exceptionally strong \ion{He}{II}$\lambda$4686 (\ion{He}{II}/H$\beta = 0.27$), enabling a direct $T_e$-based abundance determination. The non-detection of the [\ion{S}{II}] doublet and of [\ion{O}{II}]$\lambda$3729 is consistent with $n_e \gtrsim 10^{4}$~cm$^{-3}$. We adopted $n_e = 10^{4}$~cm$^{-3}$ as the fiducial density and also computed abundance solutions for $n_e = 10^{3}$ and $10^{5}$~cm$^{-3}$.

\item For the fiducial $n_e = 10^{4}$~cm$^{-3}$, we obtained $T_e([\ion{O}{III}]) = 26\,000 \pm 2900$~K, $12+\log({\rm O/H}) = 7.20 \pm 0.06$, and $\log({\rm N/O}) = -0.13 \pm 0.20$. Throughout the full range of plausible densities, the N/O ratio remains well above the median value of metal-poor \ion{H}{II} regions.

\item The PN belongs to the rare class of extremely metal-poor PNe with $12+\log({\rm O/H}) \lesssim 7.5$. The combination of low O/H and high N/O places the PN in PGC~2801026 among the most metal-poor PNe known to exhibit strong nitrogen enhancement.

\item A comparison with PNe in other dIrr, dE, and dSph galaxies showed that while N/O values in PNe in dwarf galaxies span a wide range, none of these systems combines such low O/H with elevated N/O. The PN in PGC~2801026 therefore extends the PN sample toward substantially lower metallicity and provides a unique benchmark for nitrogen production by AGB stars at the lowest metallicities.

\item The observed abundance pattern is qualitatively consistent with modern theoretical predictions for nitrogen production by low-metallicity intermediate-mass AGB stars \citep{Magrini2005,Karakas2010,Ventura2013}, supporting the role of AGB stars as efficient nitrogen polluters at extremely low metallicity. However, a quantitative comparison with the model ejecta in the N/O--He/H and N/O--N/H planes showed that models with strong hot-bottom burning ($M \gtrsim 3.5\,M_{\odot}$) overpredict the observed total nitrogen and helium abundances. The data instead set an upper limit of $\lesssim 2.5$--$3\,M_{\odot}$ on the progenitor mass.

\item The progenitor mass is consistent with the star formation history of PGC~2801026. Stars that leave the AGB now either formed in the ancient population ($\approx 0.8\,M_{\odot}$) or in the intermediate-age episode 1--4~Gyr ago ($1.1$--$1.9\,M_{\odot}$; \citealt{Makarov2012}). Only remnants of the latter heat up fast enough to ionize \ion{He}{II} while the nebula is still as compact and dense as observed, which favors a $1$--$2\,M_{\odot}$ intermediate-age progenitor. A $2$--$3\,M_{\odot}$ progenitor from the weaker star formation of the last 1~Gyr cannot be excluded.

\item The derived absolute chemical abundances are sensitive to the density and temperature structure. UV spectroscopy of the high-ionization C, N and O semi-forbidden lines is required to break this degeneracy and to provide a fully self-consistent and precise estimates of chemical abundances.
\end{itemize}

The discovery of an XMP nitrogen-enhanced PN in isolated low-mass dSph establishes PGC~2801026 as a very rare local laboratory for testing AGB nucleosynthesis at metallicities approaching those of the most metal-poor stellar populations known. Future deep UV and optical follow-up observations will enable a self-consistent determination of the physical parameters in the nebula, providing direct empirical constraints on chemical yields and nucleosynthesis of extremely metal poor AGB stars. Similarly metal-poor or even more metal-poor PNe should be expected in low-mass dSphs (including ultrafaint dSphs) when their stars go through the PN phase. However, given the low stellar masses of these dwarf galaxies, the low number of stars that they contain, and the short PN life times, the number of current PNe in these systems is expected to be quite low.

\begin{acknowledgements}
We are grateful to the referee, Laura Magrini, for the constructive comments and suggestions that helped us improve the paper.\\
IAZ acknowledges funding from the Deutsche Forschungsgemeinschaft (DFG; German Research Foundation)---project-ID 550945879. 
PP acknowledges support by FCT through the grant 2024.17990.PEX, and
Principal Investigator contract CIAAUP-092023-CTTI. 
JVM, CK acknowledge financial support from the State Agency for Research of the Spanish MCIU through Center of Excellence Severo Ochoa’ award to the Instituto de Astrofísica de Andalucía CEX2021-001131-S funded by MCIN/AEI/10.13039/501100011033, and from the project PID2022-136598NB-C32 “Estallidos8”.\\
This research used data obtained with the Dark Energy Spectroscopic Instrument (DESI). DESI construction and operations are managed by the Lawrence Berkeley National Laboratory. This material is based upon work supported by the U.S.\ Department of Energy, Office of Science, Office of High-Energy Physics, under Contract No.~DE--AC02--05CH11231, and by the National Energy Research Scientific Computing Center, a DOE Office of Science User Facility under the same contract. Additional support for DESI was provided by the U.S.\ National Science Foundation (NSF), Division of Astronomical Sciences under Contract No.~AST-0950945 to the NSF's National Optical-Infrared Astronomy Research Laboratory; the Science and Technology Facilities Council of the United Kingdom; the Gordon and Betty Moore Foundation; the Heising-Simons Foundation; the French Alternative Energies and Atomic Energy Commission (CEA); the National Council of Science and Technology of Mexico (CONACYT); the Ministry of Science and Innovation of Spain (MICINN); and by the DESI Member Institutions: \href{https://www.desi.lbl.gov/collaborating-institutions}{www.desi.lbl.gov/collaborating-institutions}.
\end{acknowledgements}

\bibliography{reference}

\end{document}